\documentclass[aps,prl,10pt,twocolumn,superscriptaddress,notitlepage,amsfonts,longbibliography,nobibnotes]{revtex4-2}

\usepackage{amsmath,amssymb,amsthm}
\usepackage{braket}
\usepackage{xcolor}
\usepackage{hyperref}
\hypersetup{
    colorlinks=true,linkcolor=blue,citecolor=blue,urlcolor=blue,
    pdftitle={Optimal Asymptotic Conversion Rates under Thermal Operations and Additional Symmetry Constraints},
    pdfauthor={Yosuke Mitsuhashi and Hiroyasu Tajima}
}

\newtheorem{theorem}{Theorem}
\newtheorem{corollary}{Corollary}

\newcommand{\tr}{\operatorname{tr}}
\newcommand{\Sym}{\operatorname{Sym}}
\newcommand{\Var}{\operatorname{Var}}
\newcommand{\GP}{\mathrm{GP}}
\newcommand{\GPC}{\mathrm{GPC}}
\newcommand{\TC}{\mathrm{TC}}
\newcommand{\TO}{\mathrm{TO}}
\newcommand{\ee}{\mathrm{e}}
\newcommand{\proj}[1]{\ket{#1}\bra{#1}}
\newcommand{\td}[2]{\mathrm{T}\!\left(#1,#2\right)}

\begin{document}

\title{Optimal Asymptotic Conversion Rates under Thermal Operations\texorpdfstring{\\}{ }and Additional Symmetry Constraints}

\author{Yosuke Mitsuhashi}
\email{yosuke.mitsuhashi@riken.jp}
\affiliation{Analytical Quantum Complexity RIKEN Hakubi Research Team,
RIKEN Center for Quantum Computing (RQC), Wako, Saitama 351-0198, Japan}
\author{Hiroyasu Tajima}
\email{hiroyasu.tajima@inf.kyushu-u.ac.jp}
\affiliation{Department of Informatics, Faculty of Information Science and Electrical Engineering,
Kyushu University, 744 Motooka, Nishi-ku, Fukuoka 819-0395, Japan}
\affiliation{JST, FOREST, 4-1-8 Honcho, Kawaguchi, Saitama 332-0012, Japan}

\begin{abstract}
We determine the optimal asymptotic conversion rate under thermal operations for arbitrary finite-dimensional quantum states and Hamiltonians, without external catalysts or coherence references.
The rate equals the minimum of the rates under Gibbs-preserving operations and time-translation-covariant operations and hence coincides with that under Gibbs-preserving covariant operations.
The joint closure of the input and output time evolutions defines a compact Lie group, allowing us to obtain an explicit rate formula from existing asymmetry conversion laws.
The key idea of our proof is to extract almost all the excess free energy while retaining the information needed for covariant conversion in a compressed system, where the conversion can be implemented at a sublinear thermodynamic cost.
The same method extends the rate formula to thermal operations with additional compact Lie group symmetries whose actions commute with the Hamiltonians.
\end{abstract}

\maketitle
\raggedbottom

\textit{Introduction.}---Quantum thermodynamics investigates how the laws of thermodynamics apply to systems governed by quantum mechanics~\cite{kosloff2013quantum,goold2016role,vinjanampathy2016quantum,binder2018thermodynamics}.
At microscopic scales, fluctuations can become significant~\cite{campisi2011colloquium}, and quantum coherence and correlations can influence thermodynamic processes~\cite{goold2016role,lostaglio2015description,lostaglio2015quantum}.
Experiments with nuclear spins have demonstrated the operation of a quantum heat engine~\cite{peterson2019engine} and shown that initial correlations can drive heat from a colder system to a hotter one~\cite{micadei2019heat}.
A central theoretical challenge is to identify the fundamental limits on such processes.
In particular, considerable effort has gone into determining which transformations between quantum states are possible under thermodynamic constraints and how efficiently they can be performed~\cite{horodecki2013fundamental,brandao2013thermal,brandao2015second}.

Quantum resource theories provide a general framework for studying state transformations under restricted operations~\cite{chitambar2019resource}.
In the resource theory of thermodynamics~\cite{lostaglio2019introductory}, a widely studied class of operations consists of thermal operations (TO), which allow a system to interact with a heat bath while conserving the total energy~\cite{horodecki2013fundamental,brandao2013thermal,janzing2000thermodynamic}.
Nonequilibrium states serve as resources because they enable transformations that would otherwise be impossible with access to a heat bath alone.
The asymptotic conversion rate quantifies the value of one such state for preparing another~\cite{brandao2013thermal}.
It measures how many target copies can be obtained per input copy in the limit of many copies, with vanishing error in the entire output state, including its coherence.

Despite substantial progress, the optimal asymptotic conversion rate under TO without auxiliary resources has remained unknown for general quantum states.
The nonequilibrium free energy determines the rate at which athermality can be distilled from arbitrary quantum states under TO~\cite{brandao2013thermal,gour2022role}.
Conversion rates to states commuting with their Hamiltonians have also been studied beyond leading order~\cite{lipkabartosik2024dichotomies}.
The role of coherence also depends on which auxiliary resources are available~\cite{brandao2013thermal,sparaciari2017resource,gour2022role}.
With correlated catalysts, free energy characterizes convertibility under suitable coherence conditions for both Gibbs-preserving covariant operations (GPC)~\cite{shiraishi2025quantum} and TO~\cite{shiraishi2025recovery}.
For unassisted conversions, a recent result gives the optimal asymptotic rate for pure states on the same system with the same Hamiltonian and commensurate energy gaps~\cite{yamanouchi2026optimal}.
The general problem also encompasses mixed states, incommensurate energy gaps, and systems with different input and output Hamiltonians.

A key difficulty is that coherence between different energies imposes constraints beyond those captured by the free energy~\cite{lostaglio2015description,lostaglio2015quantum,marvian2020coherence}.
For example, an energy eigenstate can have positive excess free energy, yet no number of copies can generate coherence between different energies under TO.
Every thermal operation both preserves the Gibbs state and is covariant under time translations~\cite{faist2015gibbs,gour2018majorization}.
The optimal asymptotic rates under Gibbs-preserving operations (GP) alone are known~\cite{wang2019resource,buscemi2019dichotomies}, and those under time-translation-covariant operations (TC) alone can be obtained from results on compact Lie group covariance~\cite{yamaguchi2026pure,yamaguchi2026quantifying}.
For GPC, which satisfy both constraints, a complete set of conditions for single-copy conversion is known~\cite{gour2018majorization}.
It has remained unclear whether these two constraints alone determine the asymptotic conversion rate under TO, or whether the physical implementation of TO imposes further restrictions.

In this work, we determine the optimal asymptotic conversion rate under TO for arbitrary finite-dimensional input and target states.
We show that it equals the smaller of the rates under GP and TC.
It follows that GPC and TO achieve the same optimal asymptotic rate, even though GPC can allow single-copy conversions that TO cannot realize~\cite{ding2021gap}.
The key is to retain the information needed for covariant conversion while extracting almost all the excess free energy.
We also determine how additional compact Lie group symmetries affect the conversion rate, a question motivated by the study of asymmetry in conjunction with other resources~\cite{mitsuhashi2026general}.
Complete proofs and related results for symmetry-constrained Gibbs-preserving operations and bipartite pure-state conversion by local operations and classical communication (LOCC) are given in our companion paper~\cite{fullpaper}.

\textit{Thermodynamic operations and asymptotic state conversion.}---Several classes of operations have been proposed in the resource theory of thermodynamics.
Thermal operations are defined by the physical steps that couple a system to a heat bath~\cite{horodecki2013fundamental,brandao2013thermal}.
A thermal operation consists of appending auxiliary systems in Gibbs states at a fixed inverse temperature $\beta>0$, applying a unitary that commutes with the total Hamiltonian, and discarding subsystems.
We allow arbitrarily large but finite-dimensional auxiliary systems and do not supply external catalysts, coherence references, or other resource states.
Throughout this work, we consider finite-dimensional input and output systems with Hamiltonians $H$ and $H'$, respectively, which need not coincide.

Thermal operations preserve equilibrium and respect the free time evolution~\cite{lostaglio2015description,lostaglio2015quantum}.
First, any TO maps the input Gibbs state $\gamma:=\ee^{-\beta H}/\tr(\ee^{-\beta H})$ to the output Gibbs state $\gamma':=\ee^{-\beta H'}/\tr(\ee^{-\beta H'})$.
Second, evolving the input state in time before applying a TO has the same effect as evolving the output state afterward.
This second property is called time-translation covariance. In units with $\hbar=1$, it reads
\begin{equation}
    \mathcal N(\ee^{-itH}X\ee^{itH})
    =\ee^{-itH'}\mathcal N(X)\ee^{itH'}
    \label{eq:TC}
\end{equation}
for every input operator $X$ and $t\in\mathbb R$.

These two properties also define useful classes of operations.
We denote by GP the class of quantum channels satisfying $\mathcal N(\gamma)=\gamma'$, by TC the class satisfying Eq.~\eqref{eq:TC}, and by GPC the class satisfying both conditions~\cite{faist2015gibbs,gour2018majorization,gour2022role}.
Thus
\begin{equation}
    \TO\subset\GPC:=\GP\cap\TC.
    \label{eq:classes}
\end{equation}
The inclusion can be strict even at the level of single-copy state conversion~\cite{ding2021gap}.

To compare the classes in the limit of many copies, we ask how many copies of a target state can be produced per input copy.
Let $\rho$ and $\sigma$ be states of the input and output systems, respectively.
For an operation class $\mathcal O$, a rate $r\geq0$ is achievable if there exists a sequence of channels $\mathcal N_n\in\mathcal O$ from $n$ input systems to $\lfloor rn\rfloor$ output systems such that
\begin{equation}
    \lim_{n\to\infty}\td{\mathcal N_n(\rho^{\otimes n})}{\sigma^{\otimes\lfloor rn\rfloor}}=0,
    \label{eq:rate}
\end{equation}
where $\mathrm T(\omega,\zeta):=\|\omega-\zeta\|_1/2$ denotes the trace distance.
Here the Hamiltonians of the multiple-copy systems are the sums of the corresponding single-copy Hamiltonians.
The optimal conversion rate $R_{\mathcal O}(\rho\to\sigma)$ is the supremum of all achievable rates.

The optimal GP and TC rates are known separately~\cite{wang2019resource,buscemi2019dichotomies,yamaguchi2026pure,yamaguchi2026quantifying}.
By Eq.~\eqref{eq:classes}, these rates give the upper bounds
\begin{equation}
    \begin{aligned}
        R_{\TO}(\rho\to\sigma)&\leq R_{\GPC}(\rho\to\sigma)\\
        &\leq\min\{R_{\GP}(\rho\to\sigma),R_{\TC}(\rho\to\sigma)\}.
    \end{aligned}
    \label{eq:upper}
\end{equation}
Does imposing both constraints at once reduce the rate further? Does requiring a thermal implementation entail an additional loss? Our main result shows that both inequalities in Eq.~\eqref{eq:upper} are equalities.

\begin{theorem}[Optimal thermal conversion rates]\label{thm:thermal-rate}
    Let $\rho$ and $\sigma$ be states on finite-dimensional systems with Hamiltonians $H$ and $H'$, respectively. At any fixed inverse temperature $\beta>0$,
    \begin{equation}
        \begin{aligned}
            R_{\TO}(\rho\to\sigma)&=R_{\GPC}(\rho\to\sigma)\\
            &=\min\{R_{\GP}(\rho\to\sigma),R_{\TC}(\rho\to\sigma)\}.
        \end{aligned}
        \label{eq:main}
    \end{equation}
\end{theorem}

Theorem~\ref{thm:thermal-rate} determines the general asymptotic conversion rate under GPC, complementing the single-copy characterization by quantum majorization~\cite{gour2018majorization}.
Gibbs preservation and time-translation covariance can be imposed simultaneously without any further reduction in the optimal rate.
Requiring a thermal implementation leaves this rate unchanged despite the single-copy separation between TO and GPC~\cite{ding2021gap}.
The result holds for pure and mixed states, including those with coherence between different energy eigenspaces.
The input and output Hilbert spaces and Hamiltonians may differ.

The GP rate in Eq.~\eqref{eq:main} is the ratio of the excess free energies of the two states~\cite{wang2019resource,buscemi2019dichotomies},
\begin{equation}
    R_{\GP}(\rho\to\sigma)=\frac{D(\rho\Vert\gamma)}{D(\sigma\Vert\gamma')},
    \label{eq:gp-rate}
\end{equation}
where $D(\omega\Vert\zeta):=\tr\bigl(\omega(\ln(\omega)-\ln(\zeta))\bigr)$ denotes the quantum relative entropy with the usual support convention.
Indeed, $D(\rho\Vert\gamma)=\beta(F_H(\rho)-F_H(\gamma))$, where $F_H(\omega):=\tr(H\omega)-S(\omega)/\beta$ and $S(\omega):=-\tr(\omega\ln(\omega))$.
The analogous identity holds for $\sigma$ with $H'$.
For a Gibbs target the ratio is understood to be infinite, since any number of copies can be prepared freely even under TO.

Theorem~\ref{thm:thermal-rate} also determines when interconversion is asymptotically reversible, meaning that the two optimal rates are positive, finite, and reciprocal.
Under GP, any two non-Gibbs states are reversible by Eq.~\eqref{eq:gp-rate}.
Suppose at least one of them is nonstationary, i.e., $[\rho,H]\ne0$ or $[\sigma,H']\ne0$.
Then interconversion under TO or, equivalently, GPC is reversible if and only if it is reversible under TC and the TC and GP rates agree in one direction.
Indeed, the GP bounds are reciprocal, so reversible interconversion under TO must saturate both.
Both TC rates must therefore be positive and their product must be at least one.
Since a TC channel cannot generate coherence from a stationary state, both states must then be nonstationary. The quantum Fisher information bound on the TC rates gives the opposite inequality~\cite{marvian2022operational}.
Thus all four classes yield the same rate in each direction.
The converse follows from Eq.~\eqref{eq:main}.
For two stationary non-Gibbs states, TO and GPC are always reversible at the GP rates, while both TC rates are infinite.

To evaluate the TC rate, we use the asymptotic conversion laws for compact Lie group symmetries~\cite{yamaguchi2026pure,yamaguchi2026quantifying}.
When energy gaps are incommensurate, the subgroup generated by time evolution need not be compact.
For example, with $H=\operatorname{diag}(0,1,\sqrt{2})$, the operators $\ee^{-itH}$ form a dense, nonclosed subgroup of a two-dimensional torus.
We can nevertheless impose exactly the same covariance constraint using the compact abelian Lie group
\begin{equation}
    \mathbb T:=\overline{\{(\ee^{-itH},\ee^{-itH'})\,|\,t\in\mathbb R\}}.
    \label{eq:time-torus}
\end{equation}
The joint closure retains the relations between input and output phases generated by the same time parameter.
For $\tau=(V,V')\in\mathbb T$, the two representations are the projections $V(\tau):=V$ and $V'(\tau):=V'$.
By continuity, covariance under time translations is equivalent to covariance under $\mathbb T$ for any finite numbers of input and output copies.

The conversion law of Ref.~\cite{yamaguchi2026quantifying} compares the symmetries preserved by the two states and the local geometry of their orbits.
The symmetry subgroups consist of the transformations that leave each state invariant,
\begin{equation}
    \begin{aligned}
        \Sym_{\mathbb T}(\rho)&:=\{\tau\in\mathbb T\,|\,V(\tau)\rho V(\tau)^\dagger=\rho\},\\
        \Sym_{\mathbb T}(\sigma)&:=\{\tau\in\mathbb T\,|\,V'(\tau)\sigma V'(\tau)^\dagger=\sigma\}.
    \end{aligned}
    \label{eq:symmetry-subgroups}
\end{equation}
A covariant channel must preserve every symmetry of its input.
The metric adjusted quantum geometric tensors (QGTs) $Q^q_{\rho,\mathbb T}$ and $Q^q_{\sigma,\mathbb T}$ quantify how the states respond to infinitesimal transformations.
These Hermitian positive semidefinite matrices are evaluated in a common real basis of the Lie algebra of $\mathbb T$.
We use $q\in[1/2,1]$, with the continuous extension at $q=1$~\cite{yamaguchi2026quantifying,fullpaper}.
Combining this asymmetry conversion law with Eqs.~\eqref{eq:main} and~\eqref{eq:gp-rate} gives the following single-copy criterion.

\begin{corollary}[Explicit thermal conversion rates]\label{cor:thermal-rate}
    If $\Sym_{\mathbb T}(\rho)\subset\Sym_{\mathbb T}(\sigma)$, then
    \begin{equation}
        \begin{aligned}
            &R_{\TO}(\rho\to\sigma)=R_{\GPC}(\rho\to\sigma)\\
            &=\sup\left\{r\geq0\,\bigg|\,
            \begin{array}{@{}l@{}}
                D(\rho\Vert\gamma)\geq rD(\sigma\Vert\gamma'),\\
                Q_{\rho,\mathbb T}^{q}\succeq rQ_{\sigma,\mathbb T}^{q}\quad\forall q\in[\frac12,1]
            \end{array}\right\},
        \end{aligned}
        \label{eq:geometric}
    \end{equation}
    where $A\succeq B$ means that $A-B$ is positive semidefinite.
    Otherwise, both rates are zero.
\end{corollary}

For a stationary target, the rate depends only on the excess free energies, even when the input is coherent.
If $[\sigma,H']=0$, the replacement channel that prepares $\sigma^{\otimes m}$ is TC for every $m$, so $R_{\TC}(\rho\to\sigma)=\infty$.
The TO, GPC, and GP rates therefore coincide.
For a pure qubit $\kappa:=\proj{0}$ with zero Hamiltonian, $D(\kappa\Vert I/2)=\ln(2)$.
The distillation rate is thus $D(\rho\Vert\gamma)/\ln(2)$ pure qubits per input copy, recovering the athermality distillation results of Refs.~\cite{brandao2013thermal,gour2022role}.
The same rate holds for the closure of TO, which lies between TO and GPC.

For pure states $\psi$ and $\phi$ of the same system with commensurate energy gaps, Corollary~\ref{cor:thermal-rate} recovers the conversion law of Ref.~\cite{yamanouchi2026optimal}.
The QGT constraint then reduces to an inequality for the energy variances~\cite{yamaguchi2026pure}.
If the subgroup condition holds and the target is nonstationary, we obtain
\begin{equation}
    \begin{aligned}
        R_{\TO}(\psi\to\phi)&=R_{\GPC}(\psi\to\phi)\\
        &=\min\left\{\frac{D(\psi\Vert\gamma)}{D(\phi\Vert\gamma)},
        \frac{\Var_\psi(H)}{\Var_\phi(H)}\right\},
    \end{aligned}
    \label{eq:pure-rate}
\end{equation}
where $\Var_\psi(H):=\tr(\psi H^2)-\tr(\psi H)^2$.
If the subgroup condition fails, the rate is zero.
Stationary targets obey Eq.~\eqref{eq:gp-rate} as above.

For mixed inputs, the rate can vanish even when the input has both positive excess free energy and nonzero quantum Fisher information for time translations.
At $q=1$ the QGT vanishes for any full-rank input but is nonzero for a nonstationary pure target~\cite{yamaguchi2026quantifying}.
The TC rate and hence both thermal rates then vanish, recovering the obstruction to coherence distillation~\cite{marvian2020coherence}.

Incommensurate gaps can make the variance bound strictly weaker than the QGT bound, even for pure states.
For the three-level Hamiltonian $H=H'=\operatorname{diag}(0,1,\sqrt{2})$, consider
\begin{equation}
    \ket{\psi}=\frac{2\ket{0}+\ket{1}+\ket{2}}{\sqrt{6}},\qquad
    \ket{\phi}=\frac{\ket{0}+\ket{1}+\ket{2}}{\sqrt{3}}.
    \label{eq:example-states}
\end{equation}
Both symmetry subgroups are trivial, since all three amplitudes are nonzero.
As explained above, $\mathbb T\simeq U(1)\times U(1)$, with the two phase rotations generated by $\proj{1}$ and $\proj{2}$.
For these pure states, all the metric adjusted QGTs reduce to the covariance matrices of the two generators~\cite{yamaguchi2026pure,yamaguchi2026quantifying},
\begin{equation}
    Q_\psi=\frac{1}{36}\begin{pmatrix}5&-1\\-1&5\end{pmatrix},\qquad
    Q_\phi=\frac{1}{9}\begin{pmatrix}2&-1\\-1&2\end{pmatrix}.
    \label{eq:example-qgt}
\end{equation}
Since $Q_\phi$ is positive definite and the matrix
\begin{equation}
    Q_\psi-\frac{1}{2}Q_\phi
    =\frac{1}{36}\begin{pmatrix}1&1\\1&1\end{pmatrix}
    \label{eq:example-qgt-difference}
\end{equation}
is positive semidefinite with a zero eigenvalue, the largest $r$ satisfying $Q_\psi\succeq rQ_\phi$ is $1/2$.
Hence $R_{\TC}(\psi\to\phi)=1/2$.
Since both states are pure and $\tr(H\psi)=\tr(H\phi)/2$, their relative entropies to the Gibbs state satisfy
\begin{equation}
    D(\psi\Vert\gamma)-\frac{1}{2}D(\phi\Vert\gamma)
    =\frac{1}{2}\ln(Z)>0,
    \label{eq:example-relative-entropy}
\end{equation}
where $Z:=\tr(\ee^{-\beta H})$.
Theorem~\ref{thm:thermal-rate} therefore gives
\begin{equation}
    R_{\TO}(\psi\to\phi)=R_{\GPC}(\psi\to\phi)=\frac{1}{2}
    \label{eq:example-rate}
\end{equation}
for every $\beta>0$.
On the other hand, the energy variances are
\begin{equation}
    \Var_\psi(H)=\frac{15-2\sqrt{2}}{36},\qquad
    \Var_\phi(H)=\frac{6-2\sqrt{2}}{9}.
    \label{eq:example-variances}
\end{equation}
It follows that
\begin{equation}
    \Var_\psi(H)-\frac{1}{2}\Var_\phi(H)
    =\frac{3+2\sqrt{2}}{36}>0.
    \label{eq:example-variance-difference}
\end{equation}
Thus the minimum of the GP rate and the energy-variance ratio is strictly larger than the actual thermal conversion rate.
The energy variance probes the QGT only along the direction $(1,\sqrt{2})^{\mathsf T}$, whereas the conversion rate in this example is determined by the constraint along $(1,-1)^{\mathsf T}$, which spans the kernel of the matrix in Eq.~\eqref{eq:example-qgt-difference}.
This illustrates why the full QGT is needed when energy gaps are incommensurate.

\textit{Achievability of the upper bound.}---To prove Theorem~\ref{thm:thermal-rate}, it suffices by Eq.~\eqref{eq:upper} to achieve every positive rate below both bounds under TO.
The difficulty is that implementing a covariant channel can itself require substantial free energy~\cite{faist2021thermodynamic,alexander2026gibbs}.
We outline the two steps of the proof given in our companion paper~\cite{fullpaper}.

First, we extract almost all the excess free energy while preserving the information needed for covariant conversion.
In each Schur--Weyl block of $\rho^{\otimes n}$, the multiplicity space is maximally mixed and carries no information about collective rotations~\cite{keyl2001estimating,christandl2006spectra,harrow2005applications}.
Restricting to typical Schur labels and energies lets us store the remaining information in a system of polynomial dimension and energy width $o(n)$.
Thermal operations conditioned on the Schur label distill pure qubits with zero Hamiltonian carrying $nD(\rho\Vert\gamma)+o(n)$ units of dimensionless free energy~\cite{horodecki2013fundamental,shiraishi2020two,fullpaper}.
Conversely, the compressed target and pure qubits carrying $mD(\sigma\Vert\gamma')+o(m)$ units suffice to reconstruct $m$ target copies with vanishing error.

Second, we implement the covariant conversion on the compressed systems.
For a non-Gibbs target, choose $0<r<\min\{R_{\GP},R_{\TC}\}$ and set $m=\lfloor rn\rfloor$. Since $r<R_{\TC}$, a TC channel converts the original copies with vanishing error. Composing it with TC reconstruction of the input and TC compression of the target gives a channel between the compressed systems.
Its energy-preserving dilation requires an auxiliary state that costs only $o(n)$ pure qubits because of the dimension and energy bounds~\cite{faist2021thermodynamic,alexander2026gibbs,fullpaper}.
Since $r<R_{\GP}$, the free energy left after reserving the reconstruction cost grows linearly in $n$ and covers this expense.
The $O(\ln(n))$ pure qubits needed to start the protocol can be distilled from a vanishing fraction of the input copies~\cite{brandao2013thermal,gour2022role}.
This leaves the limiting rate unchanged and removes the need for any external resource.

\textit{Additional symmetry constraints.}---How does the optimal rate change if the thermal operation must respect an additional symmetry?
Let $G$ be a compact Lie group with continuous, possibly projective unitary representations $U(g)$ and $U'(g)$ satisfying $[U(g),H]=[U'(g),H']=0$ for all $g\in G$.
A channel is $G$-covariant if
\begin{equation}
    \mathcal N(U(g)XU(g)^\dagger)=U'(g)\mathcal N(X)U'(g)^\dagger
    \label{eq:G-covariance}
\end{equation}
for every $g\in G$ and input operator $X$.
On multiple copies the representations act collectively as $U(g)^{\otimes n}$ and $U'(g)^{\otimes m}$.
We impose covariance on the overall channel, allowing the individual steps of its implementation to break the symmetry.

We denote the $G$-covariant subclasses of TO, GPC, and TC by $\TO_G$, $\GPC_G$, and $\TC_G$, respectively.
Since $\TO_G\subset\GPC_G=\GP\cap\TC_G$, the GP rate and the joint covariance rate bound both thermal rates.
The following extension of Theorem~\ref{thm:thermal-rate} shows that the smaller bound is again tight.

\begin{theorem}[Optimal rates with additional symmetry]\label{thm:symmetric-rate}
    For finite-dimensional states $\rho$ and $\sigma$ with Hamiltonians $H$ and $H'$ and the group actions specified above, at any fixed $\beta>0$,
    \begin{equation}
        \begin{aligned}
            R_{\TO_G}(\rho\to\sigma)&=R_{\GPC_G}(\rho\to\sigma)\\
            &=\min\{R_{\GP}(\rho\to\sigma),R_{\TC_G}(\rho\to\sigma)\}.
        \end{aligned}
        \label{eq:symmetric-TO}
    \end{equation}
\end{theorem}

Theorem~\ref{thm:thermal-rate} is recovered for the trivial group.
For general $G$, the key to achievability is to construct a single thermal operation that converts $n$ copies of $U(g)\rho U(g)^\dagger$ to $m$ copies of $U'(g)\sigma U'(g)^\dagger$ with uniformly vanishing error over $g\in G$.
The commutation relations allow the same compression and reconstruction procedures to work throughout the orbit.
The initial pure qubits can also be distilled uniformly~\cite{watanabe2026universal,fullpaper}.
Averaging the protocol over $G$ then yields an exactly $G$-covariant thermal operation~\cite{fullpaper}.

In $R_{\TC_G}$, the same channel must be covariant under both time translations and $G$.
For ordinary unitary representations we can therefore apply the asymmetry conversion law~\cite{yamaguchi2026quantifying} to $\mathbb J:=G\times\mathbb T$, with $\mathbb T$ defined in Eq.~\eqref{eq:time-torus}.
The input and output representations are $W(g,\tau):=U(g)V(\tau)$ and $W'(g,\tau):=U'(g)V'(\tau)$.

\begin{corollary}[Joint symmetry criterion]\label{cor:symmetric-rate}
    Under the assumptions of Theorem~\ref{thm:symmetric-rate}, suppose the representations are ordinary unitary representations.
    If $\Sym_{\mathbb J}(\rho)\subset\Sym_{\mathbb J}(\sigma)$, then
    \begin{equation}
        \begin{aligned}
            &R_{\TO_G}(\rho\to\sigma)=R_{\GPC_G}(\rho\to\sigma)\\
            &=\sup\left\{r\geq0\,\bigg|\,
            \begin{array}{@{}l@{}}
                D(\rho\Vert\gamma)\geq rD(\sigma\Vert\gamma'),\\
                Q_{\rho,\mathbb J}^{q}\succeq rQ_{\sigma,\mathbb J}^{q}\quad\forall q\in[\frac12,1]
            \end{array}\right\}.
        \end{aligned}
        \label{eq:geometric-G}
    \end{equation}
    Otherwise, both rates are zero.
\end{corollary}

The joint QGTs can have nonzero cross terms between the two group factors even though their actions commute.
For finite $G$, the Lie algebra of $\mathbb J$ is that of $\mathbb T$, so the QGT inequalities are unchanged.
The joint symmetry subgroup can nevertheless rule out a conversion.
For example, let $H=H'=\proj1$ on a qubit and let the generator of $G=\mathbb Z_2$ act by $\ee^{-i\pi H}$ on the input and by $I$ on the output.
Combining it with a time translation by $\pi$ acts trivially on the input but changes the sign of the output coherence.
Hence no nonstationary target can be prepared at a positive rate, even from an identical input state.

\textit{Discussion.}---Theorem~\ref{thm:thermal-rate} determines the optimal asymptotic rates of unassisted conversion under TO and GPC for arbitrary finite-dimensional states.
Both rates equal the smaller of the GP and TC rates.
For nonstationary states, the conversion is reversible precisely when it is reversible under TC and the TC and GP rates agree.
Corollary~\ref{cor:thermal-rate} expresses the optimal rate in terms of excess free energies, symmetry subgroups, and QGTs, even for incommensurate energy gaps.
Theorem~\ref{thm:symmetric-rate} extends the rate formula to additional compact Lie group symmetries.
As Corollary~\ref{cor:symmetric-rate} illustrates, the joint action of these symmetries and time translations can impose restrictions invisible to either symmetry alone.

Although TO and GPC can differ in single-copy state convertibility~\cite{ding2021gap}, our result shows that this distinction disappears at the level of optimal asymptotic conversion rates.
This is possible because the thermal protocol can be tailored to the input and target states.
Implementing a prescribed GPC channel on arbitrary inputs, by contrast, can require substantial free energy~\cite{alexander2026gibbs}.

Our results also shed light on a more general question in multi-resource theories: when can different resource constraints be treated independently~\cite{sparaciari2020first}?
For finite-group symmetries, one sufficient condition is that free operations can distinguish the points of the input orbit using a vanishing fraction of the copies and use the outcome to control the conversion~\cite{mitsuhashi2026general}.
For continuous orbits, however, arbitrarily close states prevent uniform identification of the exact orbit point.
Our construction provides an alternative approach: we retain the information needed for covariant conversion in a compressed system and process it at a sublinear cost in the other resource.
The same idea applies to certain entanglement conversions, as shown in the companion paper~\cite{fullpaper}.

An important direction for future work is to understand the scope and limitations of this separation of resources.
In thermodynamics, it remains to be understood how coherence affects second-order conversion rates beyond stationary targets~\cite{lipkabartosik2024dichotomies} and how restrictions on the size and energy range of the bath affect the attainable rates and errors.
More generally, it is natural to ask under what conditions the minimum-rate formula holds for combinations of asymmetry with other resources, such as mixed-state entanglement and magic.

\textit{Acknowledgments.}---The authors wish to thank
Kaito Watanabe,
Ryota Matsuda,
Koji Yamaguchi,
Yui Kuramochi,
and Tomohiro Shitara
for insightful discussions.
Y.M. was supported by
the RIKEN SPDR Program and
the Hakubi projects of RIKEN.
H.T. was supported by
JSPS Grants-in-Aid for Scientific Research No. JP25K00924,
MEXT KAKENHI Grant-in-Aid for Transformative Research Areas B “Quantum Energy Innovation” Grant Numbers 24H00830 and 24H00831,
JST FOREST No. JPMJFR2365,
JST MOONSHOT No. JPMJMS256E and
Royal Society International Collaboration Awards 2025 Flexigrant number ICA/R2/252240.

\textit{Note added.}---During the preparation of this article, we became aware of independent work by
Tatsuya Yamanouchi,
Fuga Ishii, and
Naoto Shiraishi, which appeared on arXiv concurrently with the present work.
Both works independently establish the same asymptotic conversion rate under thermal operations in the absence of additional symmetry constraints.
In the present work, we also determine the conversion rate under thermal operations with additional Lie-group symmetry constraints.


\begin{thebibliography}{99}

\bibitem{kosloff2013quantum}
R.~Kosloff,
Quantum Thermodynamics: A Dynamical Viewpoint,
\href{https://doi.org/10.3390/e15062100}{Entropy \textbf{15}, 2100 (2013)}.

\bibitem{goold2016role}
J.~Goold, M.~Huber, A.~Riera, L.~del Rio, and P.~Skrzypczyk,
The role of quantum information in thermodynamics---a topical review,
\href{https://doi.org/10.1088/1751-8113/49/14/143001}{J. Phys. A: Math. Theor. \textbf{49}, 143001 (2016)}.

\bibitem{vinjanampathy2016quantum}
S.~Vinjanampathy and J.~Anders,
Quantum thermodynamics,
\href{https://doi.org/10.1080/00107514.2016.1201896}{Contemp. Phys. \textbf{57}, 545 (2016)}.

\bibitem{binder2018thermodynamics}
F.~Binder, L.~A.~Correa, C.~Gogolin, J.~Anders, and G.~Adesso, eds.,
\textit{Thermodynamics in the Quantum Regime: Fundamental Aspects and New Directions},
\href{https://doi.org/10.1007/978-3-319-99046-0}{Fundamental Theories of Physics, Vol.~195 (Springer, Cham, 2018)}.

\bibitem{campisi2011colloquium}
M.~Campisi, P.~H\"anggi, and P.~Talkner,
Colloquium: Quantum fluctuation relations: Foundations and applications,
\href{https://doi.org/10.1103/RevModPhys.83.771}{Rev. Mod. Phys. \textbf{83}, 771 (2011)}.

\bibitem{lostaglio2015description}
M.~Lostaglio, D.~Jennings, and T.~Rudolph,
Description of quantum coherence in thermodynamic processes requires constraints beyond free energy,
\href{https://doi.org/10.1038/ncomms7383}{Nat. Commun. \textbf{6}, 6383 (2015)}.

\bibitem{lostaglio2015quantum}
M.~Lostaglio, K.~Korzekwa, D.~Jennings, and T.~Rudolph,
Quantum Coherence, Time-Translation Symmetry, and Thermodynamics,
\href{https://doi.org/10.1103/PhysRevX.5.021001}{Phys. Rev. X \textbf{5}, 021001 (2015)}.

\bibitem{peterson2019engine}
J.~P.~S.~Peterson, T.~B.~Batalh\~ao, M.~Herrera,
A.~M.~Souza, R.~S.~Sarthour, I.~S.~Oliveira, and R.~M.~Serra,
Experimental Characterization of a Spin Quantum Heat Engine,
\href{https://doi.org/10.1103/PhysRevLett.123.240601}{Phys. Rev. Lett. \textbf{123}, 240601 (2019)}.

\bibitem{micadei2019heat}
K.~Micadei, J.~P.~S.~Peterson, A.~M.~Souza,
R.~S.~Sarthour, I.~S.~Oliveira, G.~T.~Landi,
T.~B.~Batalh\~ao, R.~M.~Serra, and E.~Lutz,
Reversing the direction of heat flow using quantum correlations,
\href{https://doi.org/10.1038/s41467-019-10333-7}{Nat. Commun. \textbf{10}, 2456 (2019)}.

\bibitem{horodecki2013fundamental}
M.~Horodecki and J.~Oppenheim,
Fundamental limitations for quantum and nanoscale thermodynamics,
\href{https://doi.org/10.1038/ncomms3059}{Nat. Commun. \textbf{4}, 2059 (2013)}.

\bibitem{brandao2013thermal}
F.~G.~S.~L.~Brand\~ao, M.~Horodecki, J.~Oppenheim, J.~M.~Renes, and R.~W.~Spekkens,
Resource Theory of Quantum States Out of Thermal Equilibrium,
\href{https://doi.org/10.1103/PhysRevLett.111.250404}{Phys. Rev. Lett. \textbf{111}, 250404 (2013)}.

\bibitem{brandao2015second}
F.~G.~S.~L.~Brand\~ao, M.~Horodecki, N.~H.~Y.~Ng, J.~Oppenheim, and S.~Wehner,
The second laws of quantum thermodynamics,
\href{https://doi.org/10.1073/pnas.1411728112}{Proc. Natl. Acad. Sci. U.S.A. \textbf{112}, 3275 (2015)}.

\bibitem{chitambar2019resource}
E.~Chitambar and G.~Gour,
Quantum resource theories,
\href{https://doi.org/10.1103/RevModPhys.91.025001}{Rev. Mod. Phys. \textbf{91}, 025001 (2019)}.

\bibitem{lostaglio2019introductory}
M.~Lostaglio,
An introductory review of the resource theory approach to thermodynamics,
\href{https://doi.org/10.1088/1361-6633/ab46e5}{Rep. Prog. Phys. \textbf{82}, 114001 (2019)}.

\bibitem{janzing2000thermodynamic}
D.~Janzing, P.~Wocjan, R.~Zeier, R.~Geiss, and T.~Beth,
Thermodynamic Cost of Reliability and Low Temperatures: Tightening Landauer's Principle and the Second Law,
\href{https://doi.org/10.1023/A:1026422630734}{Int. J. Theor. Phys. \textbf{39}, 2717 (2000)}.

\bibitem{gour2022role}
G.~Gour,
Role of Quantum Coherence in Thermodynamics,
\href{https://doi.org/10.1103/PRXQuantum.3.040323}{PRX Quantum \textbf{3}, 040323 (2022)};
\href{https://doi.org/10.1103/PRXQuantum.4.040901}{PRX Quantum \textbf{4}, 040901(E) (2023)}.

\bibitem{lipkabartosik2024dichotomies}
P.~Lipka-Bartosik, C.~T.~Chubb, J.~M.~Renes, M.~Tomamichel, and K.~Korzekwa,
Quantum Dichotomies and Coherent Thermodynamics beyond First-Order Asymptotics,
\href{https://doi.org/10.1103/PRXQuantum.5.020335}{PRX Quantum \textbf{5}, 020335 (2024)}.

\bibitem{sparaciari2017resource}
C.~Sparaciari, J.~Oppenheim, and T.~Fritz,
Resource theory for work and heat,
\href{https://doi.org/10.1103/PhysRevA.96.052112}{Phys. Rev. A \textbf{96}, 052112 (2017)}.

\bibitem{shiraishi2025quantum}
N.~Shiraishi,
Quantum Thermodynamics with Coherence: Covariant Gibbs-Preserving Operation Is Characterized by the Free Energy,
\href{https://doi.org/10.1103/PhysRevLett.134.160402}{Phys. Rev. Lett. \textbf{134}, 160402 (2025)}.

\bibitem{shiraishi2025recovery}
N.~Shiraishi and R.~Takagi,
Recovery of the second law in fully quantum thermodynamics,
\href{https://arxiv.org/abs/2510.05642}{arXiv:2510.05642}.

\bibitem{yamanouchi2026optimal}
T.~Yamanouchi and N.~Shiraishi,
Optimal asymptotic pure-state conversion under thermal operations,
\href{https://arxiv.org/abs/2611.08974}{arXiv:2611.08974}.

\bibitem{marvian2020coherence}
I.~Marvian,
Coherence distillation machines are impossible in quantum thermodynamics,
\href{https://doi.org/10.1038/s41467-019-13846-3}{Nat. Commun. \textbf{11}, 25 (2020)}.

\bibitem{faist2015gibbs}
P.~Faist, J.~Oppenheim, and R.~Renner,
Gibbs-preserving maps outperform thermal operations in the quantum regime,
\href{https://doi.org/10.1088/1367-2630/17/4/043003}{New J. Phys. \textbf{17}, 043003 (2015)}.

\bibitem{gour2018majorization}
G.~Gour, D.~Jennings, F.~Buscemi, R.~Duan, and I.~Marvian,
Quantum majorization and a complete set of entropic conditions for quantum thermodynamics,
\href{https://doi.org/10.1038/s41467-018-06261-7}{Nat. Commun. \textbf{9}, 5352 (2018)}.

\bibitem{wang2019resource}
X.~Wang and M.~M.~Wilde,
Resource theory of asymmetric distinguishability,
\href{https://doi.org/10.1103/PhysRevResearch.1.033170}{Phys. Rev. Research \textbf{1}, 033170 (2019)}.

\bibitem{buscemi2019dichotomies}
F.~Buscemi, D.~Sutter, and M.~Tomamichel,
An information-theoretic treatment of quantum dichotomies,
\href{https://doi.org/10.22331/q-2019-12-09-209}{Quantum \textbf{3}, 209 (2019)}.

\bibitem{yamaguchi2026pure}
K.~Yamaguchi, Y.~Mitsuhashi, T.~Shitara, and H.~Tajima,
Quantum Geometric Tensor Determines the Pure-State I.I.D. Conversion Rate in the Resource Theory of Asymmetry for Any Compact Lie Group,
\href{https://doi.org/10.1103/qqf6-x85b}{Phys. Rev. X \textbf{16}, 031028 (2026)}.

\bibitem{yamaguchi2026quantifying}
K.~Yamaguchi and H.~Tajima,
Quantifying Symmetry Breaking with Metric Adjusted Quantum Geometric Tensors,
\href{https://arxiv.org/abs/2609.11926v3}{arXiv:2609.11926v3}.

\bibitem{ding2021gap}
Y.~Ding, F.~Ding, and X.~Hu,
Exploring the gap between thermal operations and enhanced thermal operations,
\href{https://doi.org/10.1103/PhysRevA.103.052214}{Phys. Rev. A \textbf{103}, 052214 (2021)}.

\bibitem{mitsuhashi2026general}
Y.~Mitsuhashi and H.~Tajima,
A General Theory of Multi-Resource Theories Involving Finite-Group Asymmetry,
\href{https://arxiv.org/abs/2609.40255}{arXiv:2609.40255}.

\bibitem{fullpaper}
Y.~Mitsuhashi and H.~Tajima,
Asymptotic conversion rates in multi-resource theories involving Lie group symmetries
(companion paper).

\bibitem{marvian2022operational}
I.~Marvian,
Operational Interpretation of Quantum Fisher Information in Quantum Thermodynamics,
\href{https://doi.org/10.1103/PhysRevLett.129.190502}{Phys. Rev. Lett. \textbf{129}, 190502 (2022)}.

\bibitem{faist2021thermodynamic}
P.~Faist, M.~Berta, and F.~G.~S.~L.~Brand\~ao,
Thermodynamic Implementations of Quantum Processes,
\href{https://doi.org/10.1007/s00220-021-04107-w}{Commun. Math. Phys. \textbf{384}, 1709--1750 (2021)}.

\bibitem{alexander2026gibbs}
R.~Alexander,
Gibbs-preserving covariant maps requiring large amounts of free energy,
\href{https://arxiv.org/abs/2612.02405}{arXiv:2612.02405}.

\bibitem{keyl2001estimating}
M.~Keyl and R.~F.~Werner,
Estimating the spectrum of a density operator,
\href{https://doi.org/10.1103/PhysRevA.64.052311}{Phys. Rev. A \textbf{64}, 052311 (2001)}.

\bibitem{christandl2006spectra}
M.~Christandl and G.~Mitchison,
The Spectra of Quantum States and the Kronecker Coefficients of the Symmetric Group,
\href{https://doi.org/10.1007/s00220-005-1435-1}{Commun. Math. Phys. \textbf{261}, 789--797 (2006)}.

\bibitem{harrow2005applications}
A.~W.~Harrow,
\emph{Applications of coherent classical communication and the Schur transform to quantum information theory},
Ph.D. thesis, Massachusetts Institute of Technology (2005),
\href{https://arxiv.org/abs/quant-ph/0512255}{arXiv:quant-ph/0512255}.

\bibitem{shiraishi2020two}
N.~Shiraishi,
Two constructive proofs on $d$-majorization and thermo-majorization,
\href{https://doi.org/10.1088/1751-8121/abb041}{J. Phys. A: Math. Theor. \textbf{53}, 425301 (2020)}.

\bibitem{watanabe2026universal}
K.~Watanabe and R.~Takagi,
Universal work extraction in quantum thermodynamics,
\href{https://doi.org/10.1038/s41467-026-69143-3}{Nat. Commun. \textbf{17}, 1857 (2026)}.

\bibitem{sparaciari2020first}
C.~Sparaciari, L.~del Rio, C.~M.~Scandolo, P.~Faist, and J.~Oppenheim,
The first law of general quantum resource theories,
\href{https://doi.org/10.22331/q-2020-04-30-259}{Quantum \textbf{4}, 259 (2020)}.

\end{thebibliography}
\end{document}